\documentclass[aps,prb,preprint,12pt]{revtex4-2}

\usepackage{amsmath, amssymb, mathtools, graphicx, xcolor,
            hyperref, siunitx, booktabs, placeins}

\hypersetup{colorlinks=true, linkcolor=blue, citecolor=blue,
            urlcolor=blue}

\newcommand{\alphasqF}{\alpha^{2}\!F}

\newcommand{\Tc}{T_{\mathrm{c}}}
\newcommand{\Wlog}{\omega_{\log}}
\newcommand{\Wbar}{\bar{\omega}_2}
\newcommand{\WactH}{7.2\%}
\newcommand{\WactC}{14.0\%}

\makeatletter
\def\frontmatter@finalspace{\addvspace{15\p@}}
\makeatother

\begin{document}

\title{What Do Eliashberg Spectral Moments Determine? Critical
Temperatures and Low-Energy Matsubara Gap Ratios in Strong-Coupling
Superconductors}
\author{Lanxuan Liang}
\affiliation{School of Mechanics and Optoelectronic Physics, Anhui University of Science and Technology, Huainan, Anhui 232001, China}

\author{Wei Li}
\altaffiliation{Corresponding author: wliustc@aust.edu.cn}
\affiliation{Center for Fundamental Physics, School of Mechanics and Optoelectronic Physics, Anhui University of Science and Technology, Huainan, Anhui 232001, China}
\date{December 22, 2026}

\begin{abstract}
Eliashberg moments $\lambda$, $\omega_{\log}$, and $\bar\omega_2$ are
standard $\Tc$ inputs. We ask how far $\Tc$ and the Matsubara gap ratio
$R_{0.2}=2\Delta(i\pi k_B\,0.2\Tc)/(k_B\Tc)$ vary when these moments are fixed.
In the empirical input-frequency window, the searched width is
$W\ge14.0\%$ for a $\mathrm{CaH_6}$-shaped illustrative spectrum
($\rho=1.267$), $W\ge7.2\%$ for the $\mathrm{H_3S}$ illustrative input
($\rho=1.144$), and $W\ge24.4\%$ for a digitized harmonic $300$~GPa
$\mathrm{LaSc_2H_{24}}$ prediction ($\rho=1.514$). $W$ is a search-observed
lower bound on the freedom of spectra sharing the same moments, not an experimental
error bar. Fixing the reduced fourth moment $q_4$ reduces the searched
envelope width to approximately one quarter of the unconstrained value in
all three illustrative cases and narrows the $\Tc$ interval to $\pm0.9\%$
($\mathrm{H_3S}$), $\pm1.8\%$ ($\mathrm{CaH_6}$), and $\pm3.1\%$
($\mathrm{LaSc_2H_{24}}$).
For $\mathrm{H_3S}$ and $\mathrm{CaH_6}$, $R_{0.2}$ inherits $11$--$19\%$
of the relative $\Tc$ variation, with $53$--$59\%$ of its within-box
variance in $\mathrm{CaH_6}$ shape-specific; no such ensemble claim is made
for $\mathrm{LaSc_2H_{24}}$. Allen--Dynes lies $6$--$10\%$ below the
envelope at physical $\mu^*$ and within $2\%$ at $\mu^*=0$, tracking typical
rather than extremal spectra. Real-axis continuations differ by $4$--$5\%$
at the $\mathrm{H_3S}$ and $\mathrm{CaH_6}$ anchors and leave the absolute
scale unresolved; if the Pad\'e scale holds, $R_{\rm ax}\simeq1.06R_{0.2}$ and
$1.09R_{0.2}$, respectively.
\end{abstract}

\maketitle

\section{Introduction}
\label{sec:intro}

The superconducting state of a phonon-mediated metal is encoded in the
Eliashberg spectral function $\alphasqF(\omega)$, which distributes the
pairing strength over phonon frequency. In isotropic single-band
Migdal--Eliashberg (ME) theory \cite{Migdal1958,Eliashberg1960}, both $\Tc$
and the gap function $\Delta(i\omega_n)$ follow from coupled nonlinear
equations on the Matsubara axis
\cite{MorelAnderson1962,McMillan1968,AllenDynes1975,Geilikman1967,Bulaevskii1988,Carbotte1990,Marsiglio2020}.
In practice $\alphasqF(\omega)$ is computed, digitized, or modelled, and is
usually summarized by a few moments---most often the mass enhancement
$\lambda=\lambda(0)$ and the logarithmic frequency $\Wlog$, sometimes together
with the second moment $\Wbar=\langle\omega^2\rangle^{1/2}$. The question
addressed here is how much of the superconducting physics remains fixed once
such a small set of moments is fixed.

The reduction of $\Tc$ to low-order spectral moments has a long and
productive history. McMillan \cite{McMillan1968} and Allen and Dynes
\cite{AllenDynes1975} expressed $\Tc$ through $\lambda$, $\Wlog$ and a weak
correction involving $\Wbar$; the Allen--Dynes formula is therefore a
three-moment formula, not a full solution of the ME equations. Morel and
Anderson \cite{MorelAnderson1962} supplied the Coulomb pseudopotential
$\mu^*$ that enters this parametrization. For the gap, Geilikman, Kresin and
Masharov \cite{Geilikman1967}, Mitrovi\'c, Zarate and Carbotte
\cite{Mitrovic1984}, and the review of Carbotte \cite{Carbotte1990}
established how strong-coupling corrections to $2\Delta_0/(k_B\Tc)$ depend on
spectral shape. A closed-form interpolation calibrated on a family of spectra
does not answer a sharper question: if two spectra share the same three
moments exactly, how far apart can their $\Tc$ be? A local functional
derivative does not answer it either: Bergmann and Rainer
\cite{BergmannRainer1973} showed how $\Tc$ responds to an infinitesimal
redistribution $\delta\alphasqF(\omega)$ around a reference spectrum, a route
revived recently for hydride spectra \cite{Camargo2026Functional}, but such
derivatives probe linearized displacements rather than the full range allowed
at fixed moments. The width of that range measures the shape sensitivity of
any three-moment estimate of $\Tc$, including Allen--Dynes.

For hydrogen-rich superconductors this question has practical weight.
Isotropic ME calculations and strong-coupling interpolations for
$\mathrm{CaH_6}$ and related hydrides \cite{EscamillaWang2025,EscamillaWang2026}
depend on how the spectrum and its moments are constructed, while anisotropy,
multiband structure, anharmonicity and vertex corrections
\cite{WangYiCho2020,MargineGiustino2013,Lucrezi2024,FloresLivas2020,Errea2015Anharmonic,Mishra2025Vertex,Mishra2026Nonadiabatic,Mishra2026Review}
modify both spectrum and solution and tunnelling now resolves the gap
structure of $\mathrm{H_3S}$ and $\mathrm{D_3S}$ \cite{Du2025Tunneling}.
Before attributing a theory--experiment difference to physics beyond
isotropic single-band ME theory, one needs to know how much freedom already
resides in the spectral shape left undetermined by a few moments.

These questions have become directly relevant to current hydride
predictions. Experiments report onset superconductivity near $270$~K in
ternary La--Sc--H samples at $190$--$270$~GPa
\cite{Song2026LaScH,Wu2026LaScH,Du2026LaScH}, while a synthesis study
found no transition in this pressure range and showed that calculated
$\Tc$ depends strongly on the electron--phonon smearing parameter
\cite{Semenok2026LaScH}. The specific stoichiometric phase
$\mathrm{LaSc_2H_{24}}$ was predicted beforehand \cite{He2024LaScH} and
examined independently \cite{Wang2026Isotropic}; its predicted harmonic
spectrum is used below only as a third illustrative input spectrum, not as
a direct interpretation of any particular experiment. How much of $\Tc$ is
fixed by $\lambda$, $\omega_{\log}$ and $\bar\omega_2$ is therefore a
question of practical consequence.

Recent work supplies a rigorous one-sided anchor. Leavens
\cite{Leavens1975,Leavens1977} and Kiessling, Altshuler and Yuzbashyan
\cite{KAY2025a,KAY2025b,KAY2025c} stated sharp upper bounds at fixed
$\lambda$ and spectral moment; these were proved and extended by Rens
\cite{Rens2026} and Kondratev \cite{Kondratev2026}. Corollary 9 of
Ref.~\cite{Rens2026} covers the symmetric Coulomb cutoff used below and
gives $k_B\Tc<0.1827\sqrt{\lambda\langle\omega^2\rangle}$ with sharper moment
bounds. These are ceilings, not two-sided constraints: at fixed $\lambda$
and $\langle\omega^2\rangle$ the maximum is a single Einstein line with
$\rho\equiv\Wbar/\Wlog=1$; once $\rho>1$ the theorem fixes no lower edge,
and the gap ratio has no analogous global bound.

We therefore solve the two-sided problem inside isotropic single-band ME
theory. Fixing $\lambda$, $\Wlog$ and $\rho=\Wbar/\Wlog$, we search for the
minimum and maximum $\Tc$ over admissible spectra in the empirical
input-spectrum frequency window ($0.1\%$ to $99.9\%$ of the cumulative
$\lambda$ weight). Every reported edge is the $\Tc$ of an explicit feasible
spectrum; the lower edge is a search result, not a rigorous bound. We compare
the searched envelope with Allen--Dynes \cite{AllenDynes1975}, add one
further spectral constraint to measure what extra shape information buys,
and analyze the Matsubara-axis ratio
$R_{0.2}=2\Delta(i\pi k_B\,0.2\Tc)/(k_B\Tc)$ and its real-axis counterpart
using matched ensembles and a common-$\rho$ decomposition.

The main results are: at the nominal anchor nodes,
$W=\WactC{}$ ($\mathrm{CaH_6}$, $\rho=1.27$) and $\WactH{}$
($\mathrm{H_3S}$, $\rho=1.14$) in the input window, while the digitized
$\mathrm{LaSc_2H_{24}}$ spectrum ($\rho=1.514$) gives $W\ge24.4\%$; the
three examples suggest an increasing spectral-shape sensitivity across
the sampled parameter regimes rather than a universal scaling law. Fixing
the fourth moment reduces the searched envelope width to approximately one
quarter of its unconstrained value in all three illustrative cases, while
fixing all four band weights leaves
$51$--$66\%$ for the $\mathrm{H_3S}$- and $\mathrm{CaH_6}$-shaped inputs;
Allen--Dynes captures the $\rho$ dependence of typical spectra rather than
that of the envelope and carries a $6$--$10\%$ overall offset at physical
$\mu^*$, which drops below $2\%$ at $\mu^*=0$; within-window spreads of
$R_{0.2}$ are about four to five times smaller than those of $\Tc$, with
$R_{0.2}$ inheriting only $11$--$19\%$ of the relative $\Tc$ variation in
elasticity and $53$--$59\%$ of its within-box variance in
$\mathrm{CaH_6}$ shape-specific; and the two real-axis continuations
differ by $4$--$5\%$ at the $\mathrm{H_3S}$ and $\mathrm{CaH_6}$ anchors,
with consistency and inversion tests pointing in opposite directions and
the absolute scale of $R_{\rm ax}$ unresolved. The relative envelope widths
are comparatively insensitive to the global spectral rescalings tested
here, whereas absolute transition temperatures remain strongly
scale-dependent; the three hydride spectra therefore serve as illustrative
input spectra rather than calibrated material predictions.

\section{Migdal--Eliashberg equations and the symmetric kernel}
\label{sec:ME}

For a given $\alphasqF(\omega)$ the isotropic single-band ME equations
determine both $\Tc$ and the gap function; they read
\begin{align}
  Z_n\Delta_n & = \pi k_B T\sum_{m=-N-1}^{N}
  \frac{M_{nm}}{\sqrt{\omega_m^{2}+|\Delta_m|^{2}}}\,\Delta_m ,
  \label{eq:gap}\\
  \omega_n(Z_n-1) & = \pi k_B T\sum_{m=-N-1}^{N}
  \frac{\lambda_{n-m}}{\sqrt{\omega_m^{2}+|\Delta_m|^{2}}}\,\omega_m ,
  \label{eq:Z}
\end{align}
with $\omega_n=\pi k_B T(2n+1)$, $\Delta_n\equiv\Delta(i\omega_n)$,
and $k_B=0.0861733$~meV/K. Here $\mu^*$ is the Morel--Anderson
pseudopotential \cite{MorelAnderson1962}, and
\begin{equation}
  \lambda_p\equiv\lambda(i\nu_p)=
  2\int_{0}^{\infty}\!d\Omega\,
  \frac{\Omega\,\alphasqF(\Omega)}{\Omega^{2}+\nu_p^{2}},
  \qquad \nu_p=2p\pi k_B T ,
  \label{eq:lambda}
\end{equation}
so that $\lambda=\lambda(0)$. Following Corollary 9 of Ref.~\cite{Rens2026},
we use the symmetric Coulomb cutoff
\begin{equation}
  M_{nm}=\lambda_{n-m}-\mu^*\theta(\omega_c-|\omega_n|)
  \theta(\omega_c-|\omega_m|) .
  \label{eq:M}
\end{equation}
Linearizing Eq.~\eqref{eq:gap} at $T\to\Tc$ replaces $Z_n$ by the
normal-state value
\begin{equation}
  Z^{(0)}_n=1+\frac{\pi k_B T}{\omega_n}
  \sum_{m=-N-1}^{N}\lambda_{n-m}\,\mathrm{sgn}(\omega_m),
  \label{eq:Z0}
\end{equation}
and gives $\Delta_n=\sum_m K_{nm}(T)\Delta_m$ with
\begin{equation}
  K_{nm}(T)=\frac{\pi k_B T}{Z^{(0)}_n|\omega_m|}M_{nm}.
  \label{eq:K}
\end{equation}
Because $M_{nm}=M_{mn}$, the diagonal similarity $A=SKS^{-1}$ with
$S_{nn}=\sqrt{Z^{(0)}_n/|\omega_n|}$ makes $A$ real symmetric,
\begin{equation}
  A_{nm}=\frac{\pi k_B T M_{nm}}
  {\sqrt{Z^{(0)}_n|\omega_n|\,Z^{(0)}_m|\omega_m|}} ,
  \label{eq:A}
\end{equation}
so all eigenvalues of $K$ are real and $\Tc$ is fixed by the largest
algebraic eigenvalue of $A$ crossing unity. At $\mu^*=0$, uniqueness of the
crossing follows from the comparison principle of Ref.~\cite{Rens2026};
at $\mu^*>0$ no analytic uniqueness result is available. Because the
symmetric Coulomb term changes discontinuously whenever a Matsubara mode
crosses $|\omega_n|=\omega_c$, $\Tc$ is determined by a cutoff-segmented root
scan that resolves every threshold $T_m=\omega_c/(m\pi k_B)$ with odd
$m=1,3,\dots,2N+1$ and takes the
highest-temperature downward crossing; every spectrum considered here has a
single decreasing crossing (SM). The segmented roots are stable against
adaptive refinement and an independent logarithmic scan to below
$10^{-6}$~K (SM).
The frequency-paired grid $n=-N-1,\dots,N$ is used with $N=150$,
a $6000$-point phonon grid on $[0.5,1500]\,\mathrm{meV}$, and
$\omega_c=1000\,\mathrm{meV}$. The material calculations use
$\mu^*=0.13$ for $\mathrm{H_3S}$ and $\mu^*=0.10$ for $\mathrm{CaH_6}$;
search-stage solves use $N=40$, and extremal endpoints are re-solved at
$N=150$ and $N=300$. Re-solving at $N=300$ changes $\Tc$ by at most
$0.015$~K over the tabulated endpoints; replacing the symmetric kernel by
the column-cutoff kernel changes $\Tc$ by at most $1.43\%$ (SM).

The Matsubara-axis gap ratio used below is
\begin{equation}
  R_{0.2}=\frac{2\Delta(i\pi k_B\,0.2\Tc)}{k_B\Tc},
  \label{eq:R02}
\end{equation}
obtained from the coupled nonlinear solutions of
Eqs.~\eqref{eq:gap}--\eqref{eq:Z}; it is not a real-axis gap ratio. For
orientation, freezing $Z$ at $Z^{(0)}$ and solving for $\Delta$ alone
underestimates $\Delta$ by $15\%$ ($\mathrm{H_3S}$) and $23\%$
($\mathrm{CaH_6}$) at $t=T/\Tc=0.2$, so the coupled solution is retained
throughout. At $\mu^*=0$ the searched upper edges stay below the tighter of
the first- and zeroth-moment bounds of Ref.~\cite{Rens2026} and reach
$84$--$91\%$ of it over the tabulated nodes; at physical $\mu^*$ the same
Corollary~9 bound applies and the upper edges reach $69$--$75\%$ over the
tabulated nodes ($69$--$71\%$ at the main endpoints). The $n=1$ bound depends
only on the fixed $\lambda$ and $\langle\omega^2\rangle$, while the $n=0$
bound uses $M_0=\int\alphasqF\,d\omega$, which differs slightly between the
physical and $\mu^*=0$ upper-edge spectra; we use one shared conservative
ceiling computed from $\max(M_0^{\rm phys},M_0^{\mu^*=0})$ (SM).

\section{Fixed-moment $\Tc$ envelope in the empirical frequency window}
\label{sec:envelope}

We determine the interval of $\Tc$ values compatible with the same three
moments. We fix $\lambda$ and $\Wlog$ at the rounded anchor values used in
the nominal search grid, $\lambda=2.3453$, $\Wlog=110.0$~meV for
$\mathrm{H_3S}$ and $\lambda=3.2896$, $\Wlog=87.4$~meV for $\mathrm{CaH_6}$,
and vary the third moment through
$\rho=\Wbar/\Wlog$; the exact input moments are $\Wlog=109.98$ and $87.43$~meV
and $\rho=1.1445$ and $1.2674$, respectively. The envelope width is
\begin{equation}
  W(\rho)=100\,\frac{\Tc^{\max}(\rho)-\Tc^{\min}(\rho)}
  {\tfrac12[\Tc^{\max}(\rho)+\Tc^{\min}(\rho)]}.
  \label{eq:W}
\end{equation}
For each node, $\Tc^{\max}$ is the largest and $\Tc^{\min}$ the smallest
value found in the union of all search runs, so $W$ is the widest searched
interval rather than a single-run value. The empirical input-spectrum
frequency window is determined from each input $\alphasqF$ as the interval
containing $0.1\%$--$99.9\%$ of the cumulative $\lambda$ weight. It is
$[12.0068,192.1977]$~meV for $\mathrm{H_3S}$ and $[12.5893,242.8370]$~meV
for $\mathrm{CaH_6}$. Admissible spectra are sums of $K\le6$ Gaussians whose
centres and $\pm3\sigma$ intervals lie in this window and whose widths are
at least $\sigma_{\min}=2.5$~meV, with non-negative
weights matched to $(\lambda,\Wlog,\Wbar)$; the search starts from two-delta
and moment-projected random configurations and locally refines the extrema.
Final values use $N=150$, with $N=300$ checks (SM). The tolerance
$\epsilon_{\rm m}=10^{-4}$ is used only to select candidate configurations; every
quoted endpoint is reconstructed from its projected Gaussian parameters and
satisfies the three moments to numerical precision (SM). Thus $W$ is a
same-moment lower bound and a search-observed sensitivity, not a proof of
the global extremum. In an independent ten-seed series at the exact input
moments, lowering $\sigma_{\min}$ to $1.25$~meV raises the union width from
$7.44\%$ to $7.80\%$ ($\mathrm{H_3S}$) and from $14.22\%$ to $14.56\%$
($\mathrm{CaH_6}$), whereas $\sigma_{\min}=5.0$~meV lowers it to $6.20\%$
and $12.74\%$ (Table~\ref{tab:robust} and SM). The $\sigma_{\min}=2.5$~meV
control at the exact moments agrees with the nominal union at the rounded
anchor nodes within run scatter; the nominal rows collect the searches at the
rounded nodes, whereas these three rows form an independent exact-moment
series.

\begin{figure*}[t]
  \centering
  \includegraphics[width=\linewidth]{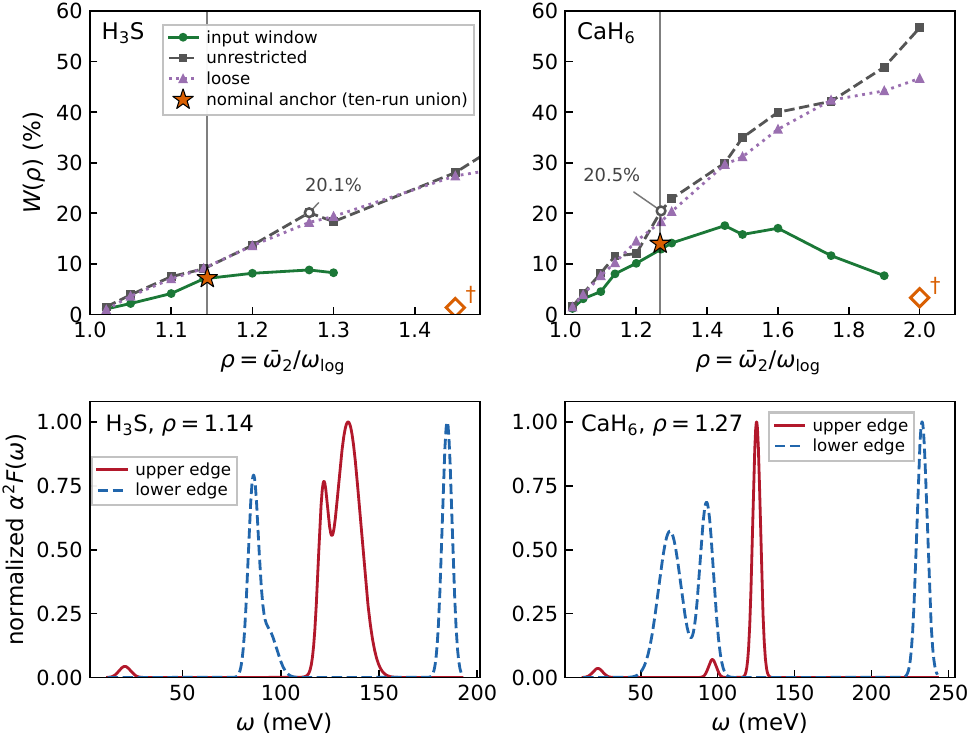}
  \caption{Top: searched fixed-moment width $W(\rho)$ in the empirical
    input-spectrum frequency window (green), unrestricted window (gray),
    and loose window (purple); stars mark the ten-run nominal anchor unions
    (rounded search nodes) plotted at the corresponding input moments
    $\rho=1.144$ and $1.267$, and vertical lines mark the same $\rho$. The
    unrestricted gray curves give $20.1\%$ ($\mathrm{H_3S}$) and
    $20.5\%$ ($\mathrm{CaH_6}$) at $\rho=1.27$ ($0.4$~pp apart) and $9.7\%$
    and $11.6\%$ at $\rho=1.14$ ($1.9$~pp apart); each unrestricted point is
    a single run without an estimated seed noise. Daggered points at $\rho=1.45$ ($\mathrm{H_3S}$) and $2.00$
    ($\mathrm{CaH_6}$) lie within $5\%$ of the moment-feasibility boundary,
    where $W$ is governed by geometric truncation. Bottom: extremal Gaussian
    spectra realizing the lower and upper edges at the rounded anchor moments
    $\rho=1.14$ and $1.27$.}
  \label{fig:envelope}
\end{figure*}

Moment feasibility bounds $\rho$. The analytic two-endpoint conservative
limit at $\epsilon_{\rm m}=10^{-4}$ is $\rho\le1.563$ ($\mathrm{H_3S}$) and $2.250$
($\mathrm{CaH_6}$), and hard-truncated Gaussians give $1.478$ and $2.092$.
The search retains eight $\mathrm{H_3S}$ nodes $1.02$--$1.45$ and thirteen
$\mathrm{CaH_6}$ nodes $1.02$--$2.00$, and the
Fig.~\ref{fig:envelope} range is a display cut at $0.9$ of the highest
witness rather than a physical boundary.

Figure~\ref{fig:envelope} and Table~\ref{tab:W} give the main envelope
result. At the nominal anchor nodes ($\rho=1.14$ for $\mathrm{H_3S}$ and
$1.27$ for $\mathrm{CaH_6}$), the union over ten runs in the empirical
input-spectrum frequency window is $W\ge\WactC{}$ for $\mathrm{CaH_6}$
($269.1$--$309.7$~K; the absolute $\Tc$ scale of this spectrum is uncalibrated,
see Sec.~\ref{sec:hydrides}) and $W\ge\WactH{}$ for $\mathrm{H_3S}$
($244.6$--$262.9$~K); single runs give $13.2\pm0.5\%$ and $6.9\pm0.2\%$, and
the union is the width of the pooled runs. The grid runs of
Table~\ref{tab:W} give $7.2\%$ and $13.8\%$ at these rounded nodes
($244.8$--$262.9$~K and $269.6$--$309.6$~K), consistent within run scatter.
At the exact input moments the independent ten-seed control at
$\sigma_{\min}=2.5$~meV gives $7.44\%$ and $14.22\%$
(Table~\ref{tab:robust}). The loose window at the exact input moments gives
$9.12\%$ and $18.35\%$, and the unrestricted $[0.5,1500]$~meV window $9.03\%$
and $20.48\%$. The lower edge is the
lowest $\Tc$ found by the search, not a variational bound; changing the
number of random starts changes the anchor width nonmonotonically by less
than one percentage point for both materials (SM). The variation of $W$ with
the input window is quantified in Sec.~\ref{sec:hydrides}. In the
unrestricted window the two materials are close only near $\rho=1.27$:
there the widths are $20.1\%$ ($\mathrm{H_3S}$) and $20.5\%$
($\mathrm{CaH_6}$), $0.4$~pp apart, whereas at $\rho=1.14$ they are $9.7\%$
and $11.6\%$ ($1.9$~pp apart; the $\mathrm{H_3S}$ actual-moment point is
$9.0\%$), so the curves do not coincide over the whole $\rho\lesssim1.3$
range (Fig.~\ref{fig:envelope}); each unrestricted point is a single run
without an estimated seed noise. The empirical input window and the
additional spectral constraints discussed below reduce this freedom.

A third illustrative anchor tests a regime of larger $\rho$ with nearly
the same coupling. Digitizing Fig.~3C of the harmonic $300$~GPa
$\mathrm{LaSc_2H_{24}}$ prediction \cite{He2024LaScH} (Sec.~\ref{sec:hydrides}
and SM Sec.~S7) gives an input spectrum with exact moments
$\lambda=3.34$, $\Wlog=84.785$~meV, $\Wbar=128.36$~meV,
$\rho=1.514$, and $q_4=1.8996$. Ten unconstrained runs at these moments
give $W=23.20\pm0.74\%$ and a union interval of $282.8$--$361.6$~K, i.e.\
$W\ge24.4\%$, while five constrained pairs with $q_4=1.8996$ fixed give
$W=5.89\pm0.26\%$ and a union of $6.24\%$ ($321.97$--$342.69$~K), a ratio
of $0.255$ to the unconstrained union. The progression
$7.2\%\to14.0\%\to24.4\%$ across the $\mathrm{H_3S}$,
$\mathrm{CaH_6}$-shaped, and $\mathrm{LaSc_2H_{24}}$ inputs is consistent
with the larger shape freedom at larger $\rho$, but the three inputs also
differ in frequency window, spectral shape, and digitization; it should
not be read as a universal $W(\rho)$ law.

\begin{table}[htbp]
\centering
\caption{Searched $\Tc$-envelope width $W(\rho)$ (in percent) in the
empirical input-spectrum frequency window at selected nodes, using $N=150$.
Entries are union-of-runs widths; the input moments and the rounded nominal
anchor nodes are listed in Table~\ref{tab:mat}. Daggers mark nodes within $5\%$ of the hard-truncated
moment-feasibility boundary ($\rho=1.478$ for $\mathrm{H_3S}$ and $2.092$ for
$\mathrm{CaH_6}$), where $W$ is governed by geometric truncation. A dash
denotes a node that is search-undecided or analytically excluded.}
\label{tab:W}
\small
\begin{tabular}{@{}lcc@{}}
\toprule
$\rho$ & $\mathrm{H_3S}$ & $\mathrm{CaH_6}$ \\
\midrule
1.02 & 1.10 & 1.20 \\
1.14 & 7.2 & 8.0 \\
1.27 & 8.8 & 13.8 \\
1.30 & 8.3 & 14.1 \\
1.45 & 1.4$^\dagger$ & 17.6 \\
1.60 & -- & 17.1 \\
1.75 & -- & 11.6 \\
2.00 & -- & 3.3$^\dagger$ \\
\bottomrule
\end{tabular}
\end{table}

{\sloppy The spectral pattern behind the edges is clear at both anchors.
Using the four bands $<0.5\Wlog$, $0.5\Wlog$--$\Wbar$,
$\Wbar$--$2\Wbar$, and $>2\Wbar$, the $\lambda$ shares are
$7.0/48.3/44.7/0\%$ for the input $\mathrm{H_3S}$ spectrum and
$17.7/43.0/37.5/1.8\%$ for $\mathrm{CaH_6}$. The upper-edge spectra place
$9.3/24.5/66.1/0\%$ ($\mathrm{H_3S}$) and $19.4/6.7/73.9/0\%$
($\mathrm{CaH_6}$); the lower-edge spectra place $0/69.8/30.2/0\%$ and
$0/87.0/0/13.0\%$ (SM). The extremal and input spectra therefore differ
substantially in band occupancy: for example, the $\mathrm{CaH_6}$ lower
edge puts $13.0\%$ above $2\Wbar$ where the input has $1.8\%$, and the
$\mathrm{H_3S}$ lower edge has no weight below $0.5\Wlog$ where the input
has $7.0\%$. Extremal and input spectra therefore belong to different
spectral shape classes even when both are Gaussian sums.\par}

One more piece of spectral information sharpens the envelope. We add, one at
a time, the reduced fourth moment $q_4=\langle\omega^4\rangle/\Wbar^4$
(with $\langle\cdot\rangle$ weighted by $\alphasqF(\omega)/\omega$), the
$\lambda$ share below $0.5\Wlog$ ($f_{\rm low}$) and above $2\Wbar$
($f_{\rm high}$), and all four band shares. The targets are the values of
the input spectrum itself, so the constrained widths answer the question
``given the $q_4$ of the input spectrum''. The search observes a reduction
of $W$ to $26$--$27\%$ of $W_U$ when $q_4$ is fixed for
$\mathrm{H_3S}$ and $\mathrm{CaH_6}$, and to $25.5\%$ for
$\mathrm{LaSc_2H_{24}}$; for the first two it falls to $23$--$25\%$ when
$q_4$ and $f_{\rm low}$ are both fixed. Fixing $f_{\rm high}$ leaves
$\mathrm{H_3S}$ unchanged (its target is zero) and reduces $\mathrm{CaH_6}$
to $90\%$; the four band shares leave $66\%$ and $51\%$
(Table~\ref{tab:constraints}). Fixing $q_4$ narrows the $\Tc$ interval to
$\pm0.9\%$ ($\mathrm{H_3S}$, $249.1$--$253.8$~K) and $\pm1.8\%$
($\mathrm{CaH_6}$, $288.9$--$299.7$~K), and fixing the four band shares to
$\pm2.4\%$ and $\pm3.5\%$. Because both $W$ and $W_U$ are search lower
bounds, the ratio has no guaranteed direction; it measures the information
content of the added moment as seen by the search. Every constraint interval
contains the $\Tc$ of the input spectrum, and widening the $q_4$ tolerance
to $\pm2\%$, $\pm5\%$ and $\pm10\%$ recovers $W$ monotonically (SM).

\begin{table}[htbp]
\centering
\caption{Constrained fixed-moment searches at the rounded nominal anchor nodes.
$W$ is the mean $\pm$ standard deviation over five independent seeds (in
percent); the second entry is $W_{\rm constrained}/W_U$ with $W_U$ the
unconstrained control of the same batch ($6.88\%$ for $\mathrm{H_3S}$ and
$13.12\%$ for $\mathrm{CaH_6}$), so that the ratios compare like with like.
The nominal unconstrained row of Table~\ref{tab:robust} pools this control
batch with an independent five-seed batch ($N=10$). The $\Tc$ intervals
spanned by the union are $249.1$--$253.8$~K ($\mathrm{H_3S}$, $\pm0.9\%$)
and $288.9$--$299.7$~K ($\mathrm{CaH_6}$, $\pm1.8\%$) for fixed $q_4$, and
$247.4$--$259.5$~K ($\pm2.4\%$) and $283.0$--$303.7$~K ($\pm3.5\%$) with
the four band shares fixed.}
\label{tab:constraints}
\small
\begin{tabular}{@{}lcc@{}}
\toprule
constraint & $\mathrm{H_3S}$ & $\mathrm{CaH_6}$ \\
\midrule
unconstrained $W_U$ & $6.88\pm0.23$ (union 7.21) & $13.12\pm0.29$ (union 13.63) \\
fixed $q_4$ & $1.83\pm0.04$ / $0.266\pm0.011$ & $3.49\pm0.25$ / $0.266\pm0.016$ \\
fixed $f_{\rm low}$ & $5.11\pm0.05$ / $0.743\pm0.027$ & $9.27\pm0.60$ / $0.706\pm0.040$ \\
fixed $f_{\rm high}$ & $6.83\pm0.20$ / $0.993\pm0.052$ & $11.74\pm0.32$ / $0.895\pm0.020$ \\
fixed $q_4+f_{\rm low}$ & $1.72\pm0.08$ / $0.251\pm0.017$ & $3.05\pm0.16$ / $0.233\pm0.014$ \\
fixed four bands & $4.52\pm0.15$ / $0.657\pm0.030$ & $6.65\pm0.22$ / $0.506\pm0.017$ \\
\bottomrule
\end{tabular}
\end{table}

\section{Ensembles, $R_{0.2}$, and the real-axis comparison}
\label{sec:ensemble}

Table~\ref{tab:ens} reports matching statistics for $\Tc$ and $R_{0.2}$
using symmetric-kernel ensembles: $3000$ $\mathrm{H_3S}$ and $500$ original
plus $500$ supplemental $\mathrm{CaH_6}$ spectra at fixed
$(\lambda,\Wlog)$, $\rho\in[1,2]$, plus $1000$ input-window spectra per
material. Within fixed-$\rho$ windows the relative spread of $\Tc$ is four
to five times that of $R_{0.2}$ in every ensemble. The extremal $R_{0.2}$ search at the actual input moments gives
$W_R=1.37\%$ for $\mathrm{H_3S}$ ($\rho=1.144$, $[4.824,4.890]$) and
$2.92\%$ for $\mathrm{CaH_6}$ ($\rho=1.267$, $[5.181,5.335]$), ratios
$W_{\Tc}/W_R=5.3$ and $4.8$. At $t=0.1$--$0.5$ the full input-window
ensembles give relative spreads of $R_t=2\Delta(i\pi k_B t\Tc)/(k_B\Tc)$ of
$0.77$--$0.98\%$ ($\mathrm{H_3S}$) and $1.97$--$2.38\%$
($\mathrm{CaH_6}$), so $t=0.2$ is representative of the low-Matsubara range
(SM).

\begin{table}[htbp]
\centering
\caption{Matching-statistics ensemble comparison of $\Tc$ and $R_{0.2}$ for
the original and input-window ensembles. ``within'' is the mean
relative standard deviation inside twenty equal-count $\rho$ windows.}
\label{tab:ens}
\small
\begin{tabular}{@{}llccccc@{}}
\toprule
ensemble & material & $n$ & $\sigma_{\Tc}/\Tc$ & $\sigma_R/R$ &
within $\Tc$ & within $R_{0.2}$ \\
\midrule
original & $\mathrm{H_3S}$ & 3000 & 13.15\% & 2.46\% & 7.73\% & 1.56\% \\
original & $\mathrm{CaH_6}$ & 500 & 14.61\% & 2.78\% & 7.53\% & 1.54\% \\
input window & $\mathrm{H_3S}$ & 1000 & 2.98\% & 0.81\% & 0.67\% & 0.16\% \\
input window & $\mathrm{CaH_6}$ & 1000 & 8.19\% & 2.02\% & 1.63\% & 0.34\% \\
\bottomrule
\end{tabular}
\end{table}

For a common-$\rho$ comparison, both ensembles are truncated to
$[1.00137,1.34347]$ ($\mathrm{H_3S}$, five boxes of width $0.05$) and
$[1.00207,1.74859]$ ($\mathrm{CaH_6}$, eleven boxes), keeping boxes with at
least ten members. With $y=\ln R_{0.2}$ and $z=\ln\Tc$ centred in each box
and $S_y^2=\varepsilon^2S_z^2+S_u^2$, the original [input-window] ensembles
give $\varepsilon=-0.174$ [$-0.194$] ($\mathrm{H_3S}$) and $-0.131$
[$-0.113$] ($\mathrm{CaH_6}$), with unexplained fractions $S_u/S_y=0.520$
[$0.424$] and $0.727$ [$0.768$]. The $\Tc$ variation therefore carries
about $73\%$ and $82\%$ of the $R_{0.2}$ variance in $\mathrm{H_3S}$ but
only $47\%$ and $41\%$ in $\mathrm{CaH_6}$, where $53$--$59\%$ of the
within-box variance of $R_{0.2}$ is shape-specific (the variance share
$S_u^2$); equivalently the elasticity is $11$--$19\%$,
because the relative $R_{0.2}$ spread is four to five times smaller than
that of $\Tc$.

The Allen--Dynes curve uses exactly the same three moments. Its absolute
value lies $6$--$10\%$ below the envelope at physical $\mu^*$ and follows the
median of the ensemble rather than the envelope midpoint: at
$\mathrm{H_3S}$ $\rho=1.27$ the normalized value is $1.083$, the median
$1.081$, and the midpoint $1.136$, while for $\mathrm{CaH_6}$ at
$\rho=1.267$ the four normalized values agree within $1\%$. Where the
envelope is asymmetric about the median, Allen--Dynes therefore sits on the
median and below the midpoint; beyond $\rho\simeq1.2$ ($\mathrm{H_3S}$) and
$\simeq1.5$ ($\mathrm{CaH_6}$) the envelope itself departs from typical
spectra ($\mathrm{CaH_6}$ at $\rho=2.0$: $1.53$ against $1.74$), and AD
follows the former. Allen--Dynes thus tracks the $\rho$ dependence of
typical spectra rather than that of the envelope. The overall offset is a
$\mu^*$ effect: at $\rho=1$ (single Einstein line) the AD--ME difference is
$-7.9\%$ ($\mathrm{H_3S}$) and $-6.4\%$ ($\mathrm{CaH_6}$) at physical
$\mu^*$, but only $-0.6\%$ and $-0.7\%$ at $\mu^*=0$; at the rounded anchor nodes
the corresponding differences are $-9.5\%$ and $-6.0\%$ at physical $\mu^*$
and $-0.7\%$ and $+1.8\%$ at $\mu^*=0$, where AD enters the envelope at
$4/8$ and $10/13$ nodes (SM).

\begin{figure}[htbp]
  \centering
  \includegraphics[width=\linewidth]{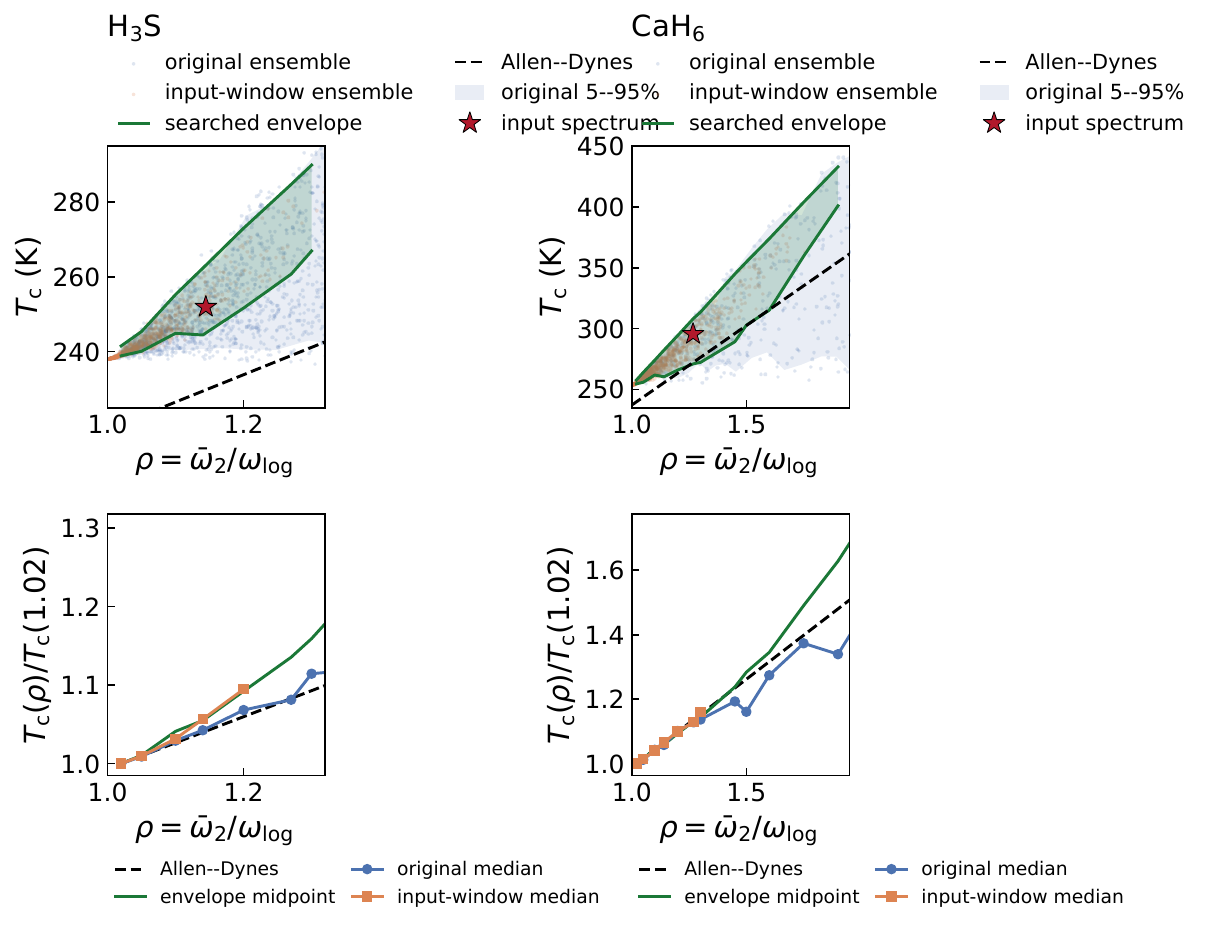}
  \caption{Fixed-moment ME envelope (green), Allen--Dynes curve (dashed),
  original and input-window ensembles (blue and orange, with $5$--$95\%$
  bands), and input spectra (stars). Top: absolute $\Tc(\rho)$. Bottom:
  normalized $T_c(\rho)/T_c(1.02)$, showing that AD follows the
  $\rho$ dependence of typical spectra while carrying an overall offset.
  At the rounded anchor nodes the midpoint offset AD$-$ME is $-9.5\%$ and $-6.0\%$
  at physical $\mu^*$ and $-0.7\%$ and $+1.8\%$ at $\mu^*=0$ (SM).}
  \label{fig:ens}
\end{figure}

For $R_{0.2}$ we fit its dependence on
$\theta=k_B\Tc/(\hbar\Wlog)$ with $k_B=0.0861733\,\mathrm{meV/K}$,
among four forms (quadratic, $c_0+c_1/\theta$, $c_0+c_1\ln\theta$,
$c_0+c_1\theta^{-p}$) by nested grouped cross-validation: ten contiguous
outer $\rho$ folds and five inner folds select $p$ and the model with
monotonicity enforced. Table~\ref{tab:fit} gives the selected fits. The
power form is selected in all ten outer folds for both materials over
$\theta\in[0.184,0.332]$ ($\mathrm{H_3S}$) and $[0.250,0.445]$
($\mathrm{CaH_6}$), with outer RMS ratios $0.321$ and $0.393$ and residual
over total standard deviation $0.315$ and $0.373$. For $\mathrm{CaH_6}$ the
inverse form is a near tie ($0.392$ pooled outer ratio) and the fit is a
smooth trend rather than an accurate one-variable function. Because $p$ and
the asymptote $c_0$ are strongly degenerate, we report the full-sample
optimum $p=2.55$ and $2.40$ together with the range of exponents selected in
the outer folds ($1.65$--$2.10$ and $1.55$--$2.65$) and do not assign a
physical meaning to the asymptote. The fit is used only as an interpolating
curve. At fixed $\Wlog$, $\theta$ is proportional to $\Tc$ within each
material, so this is an empirical trend rather than a universal scaling law.

\begin{table}[htbp]
\centering
\caption{Fits of $R_{0.2}$ versus
$\theta=k_B\Tc/(\hbar\Wlog)$ for the original ensembles:
$R_{0.2}=c_0+c_1\theta^{-p}$. $p$ is the full-sample optimum with the
outer-fold range in parentheses; $R^2$ and residual over total standard
deviation use that optimum; ``CV ratio'' is the nested grouped out-of-fold
RMS divided by the sample standard deviation of $R_{0.2}$ (SM).}
\label{tab:fit}
\small
\begin{tabular}{@{}lccccc@{}}
\toprule
material & selected form & $p$ (outer range) & $R^2$ & resid./total & CV ratio \\
\midrule
$\mathrm{H_3S}$ & $c_0+c_1\theta^{-p}$ & 2.55 (1.65--2.10) & 0.901 & 0.315 & 0.321 \\
$\mathrm{CaH_6}$ & $c_0+c_1\theta^{-p}$ & 2.40 (1.55--2.65) & 0.861 & 0.373 & 0.393 \\
\bottomrule
\end{tabular}
\end{table}

\begin{figure}[htbp]
  \centering
  \includegraphics[width=\linewidth]{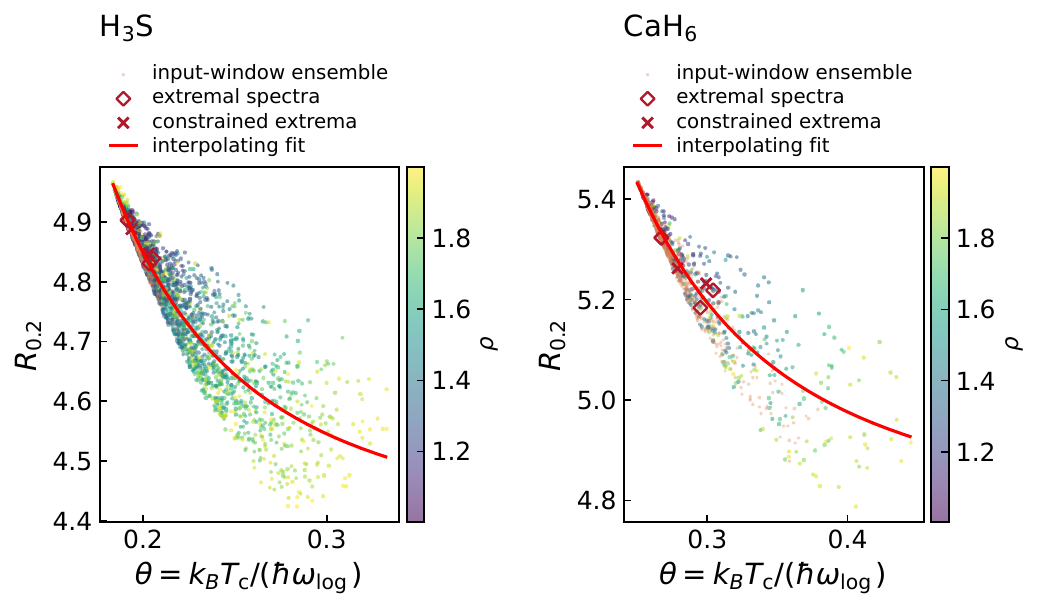}
  \caption{The Matsubara-axis gap ratio $R_{0.2}$ at $t=0.2$ versus
  $\theta=k_B\Tc/(\hbar\Wlog)$ across the original and input-window
  ensembles, with extremal spectra overlaid and the power-law interpolating
  curve.}
  \label{fig:R02}
\end{figure}

We also examined the real-axis ratio
$R_{\rm ax}=2\Delta_{\rm ax}/(k_B\Tc)$, where $\Delta_{\rm ax}$ is the
smallest positive root of $\operatorname{Re}\Delta(\omega=\Delta)=\Delta$,
using a Pad\'e continuation and a direct finite-$T$
Marsiglio--Schossmann--Carbotte solution from the same symmetric-kernel
Matsubara solution (Table~\ref{tab:rax}); at the $\mathrm{H_3S}$ anchor
$R_{\rm ax}^{\rm P}$, $R_{\rm ax}^{\rm dir}$, $R_{0.2}$, and $R_{\rm MZC}$
are $5.163$, $4.943$, $4.866$, and $5.13$, and at $\mathrm{CaH_6}$ they are
$5.692$, $5.393$, $5.233$, and $5.55$, with direct-minus-Pad\'e differences
of $-4.3\%$ and $-5.3\%$. The two continuations agree to $0.08\%$ on
Einstein spectra and to $0.3\%$ on four $\mathrm{H_3S}$ Gaussian-sum
extremal spectra, which tests numerical convergence and internal
consistency on simple spectra but does not establish physical accuracy at
the anchors or decide which continuation errs there. Approximate
Gaussianization and Gaussian smoothing up to $3$~meV with moment
reprojection leave the $4$--$5\%$ discrepancy unchanged, so its origin is
unresolved. The evidence is mixed: the Pad\'e ratio increases monotonically
along the reference sequence $1.000\to1.022\to1.054\to1.061\to1.088$, which
favors the Pad\'e scale, whereas Hilbert inversion favors the direct
solution (SM). On the $\mathrm{CaH_6}$ lower-edge spectrum the direct ratio
is $0.889$, the only value below unity, stable to tail closure and cutoff;
that spectrum is excluded from adjudication because its direction is
anomalous, not because its tail is uncontrolled (SM). Neither continuation
is a physical gap function; if the Pad\'e scale holds,
$R_{\rm ax}\simeq1.06R_{0.2}$ ($\mathrm{H_3S}$) and $1.09R_{0.2}$
($\mathrm{CaH_6}$).

\begin{table}[htbp]
\centering
\caption{Anchor values of the real-axis ratio from the Pad\'e continuation
($N_s=120$) and the direct solution ($\delta=0.1$~meV, $h=0.125$~meV),
compared with the Matsubara ratio $R_{0.2}$ and the strong-coupling
interpolation $R_{\rm MZC}$ of Ref.~\cite{Mitrovic1984}. Numbers in
parentheses are ratios to $R_{0.2}$; the last column is
$100(\text{direct}-\text{Pad\'e})/\text{Pad\'e}$. Here $R_{0.2}$ uses the
same $N_s=120$ Matsubara solution as the Pad\'e input;
Table~\ref{tab:mat} lists $N=150$ values. The absolute scale of
$R_{\rm ax}$ remains unresolved.}
\label{tab:rax}
\small
\begin{tabular}{@{}lccccc@{}}
\toprule
material & $R_{0.2}$ & $R_{\rm ax}^{\rm P}$ & $R_{\rm ax}^{\rm dir}$ &
$R_{\rm MZC}$ & diff.\ (\%) \\
\midrule
$\mathrm{H_3S}$ & 4.866 & 5.163 (1.061) & 4.943 (1.016) & 5.13 & $-4.3$ \\
$\mathrm{CaH_6}$ & 5.233 & 5.692 (1.088) & 5.393 (1.031) & 5.55 & $-5.3$ \\
\bottomrule
\end{tabular}
\end{table}

\section{Hydride context, constrained searches, and robustness}
\label{sec:hydrides}

The $\mathrm{H_3S}$ input spectrum is illustrative rather than a
reproducible benchmark. It was derived from a $\mathrm{QE}$ \texttt{matdyn}
output by suppressing a low-frequency broadening pedestal with a power-law
ramp and rescaling to $\lambda=2.3445$ and $\Wlog=110$~meV; the selected
ramp parameters were not archived, nor was the raw \texttt{a2F.dos1}. The
value $\Wlog=110$~meV was itself obtained by choosing the ramp parameters to
minimize $|\Wlog-110~\mathrm{meV}|$, so it is a processed rather than a
raw spectral property. The cleaned moments are $\lambda=2.3453$ and
$\Wlog=109.98$~meV. Because the input-window lower edge ($12.0$~meV) and
the $20.7$~meV low-frequency peak of the extremal $\mathrm{H_3S}$ spectrum
lie close to the suppressed region, the $\mathrm{H_3S}$ widths depend on
this preprocessing. Raising the input-window lower edge to $20$ and
$30$~meV changes the anchor width from $7.22\%$ to $6.53\%$ and $5.56\%$
within the same ten-seed series (Table~\ref{tab:robust}), well outside the
run-to-run scatter of $0.24$
percentage points. We therefore treat $\mathrm{H_3S}$ as an
illustrative example and place the quantitative conclusions on the
$\mathrm{CaH_6}$ spectrum, a digitization of the violet squares in Fig.~1
of Ref.~\cite{EscamillaWang2025} at $200$~GPa (total spin-summed spectrum
with $\eta_{\rm el\text{-}ph}=0.006$~Ry). Perturbing its points by $5\%$
with $\pm2\%$ peak shifts leaves the moments stable
($\lambda=3.2900\pm0.0075$, $\Wlog=87.47\pm1.02$~meV,
$\rho=1.2674\pm0.0010$, $\Tc=295.8\pm3.4$~K); this tests random noise only
(SM). The source paper gives no numerical moments or tabulated spectrum
beyond Fig.~1, and its Fig.~3 quotes a self-consistent $\Tc\simeq227$~K and
an Allen--Dynes $\Tc\simeq184$~K at the same $\eta_{\rm el\text{-}ph}$, a
ratio of $1.23$ against $1.086$ for our digitization. The source text does
not specify whether its Allen--Dynes curve includes the $f_1$, $f_2$
correction factors; comparing both forms with the $\eta_{\rm el\text{-}ph}=0.006$
and $0.03$~Ry spectra gives mixed support (SM), while the self-consistent
value $\Tc^{\rm ME}=295.6$~K remains about $30\%$ above the source $227$~K,
and a global amplitude/frequency scaling cannot simultaneously reproduce
the source $\Tc^{\rm ME}$ and $\Tc^{\rm AD}$ under either convention (SM).
We therefore use the digitized spectrum as a $\mathrm{CaH_6}$-shaped
illustrative spectrum and study only widths at fixed moments. The offset
does not affect $W$: rescaling the spectrum at fixed $\rho$ over
$\lambda=2.80$--$3.29$ leaves the union widths within $0.7$ percentage
points (SM). Multiplying the weight below $40$~meV or above $150$~meV by
$0.8$ or $1.2$ moves $\rho$ between $1.238$ and $1.295$ and gives unions
$12.8$--$14.8\%$, about one percentage point beyond the run-to-run scatter
(SM). Both spectra were
interpolated on the common $6000$-point grid; their moments and
symmetric-kernel solutions are collected in Table~\ref{tab:mat}. The actual
$\rho$ values ($1.1445$ and $1.2674$) lie within the populated range of the
envelope, and the ME values ($252.0$ and $295.6$~K) are bracketed by
feasible extremal spectra carrying the same three moments. The comparison
thus measures the shape interval permitted by the same moments around each
material and does not attribute the difference between isotropic ME $\Tc$
and experiment to a specific extension of the theory.

An independent ternary anchor is provided by the harmonic $300$~GPa
prediction for $\mathrm{LaSc_2H_{24}}$, which reports $\lambda=3.34$,
$\Wlog=968$~K ($83.416$~meV), and $\Tc=303$--$329$~K for
$\mu^*=0.16$--$0.10$ \cite{He2024LaScH}. Its tabulated moments are close
to those of our $\mathrm{CaH_6}$-shaped spectrum ($\lambda=3.2896$) but
give a larger $\rho$. Since no numerical $\alphasqF$ table was published,
we digitized Fig.~3C of that work with amplitude scaling only to
$\lambda=3.34$; the primary peak-aware route A2 gives
$\Wlog=84.785$~meV ($983.9$~K, $+1.64\%$ from the tabulated $968$~K),
$\Wbar=128.36$~meV, $\rho=1.514$, $q_4=1.8996$, and a $0.1/99.9\%$ window
of $2.14$--$264.91$~meV. All moments and constraint targets in this case
are computed from that single A2 spectrum; the row-centroid and blue-curve
routes ($\rho=1.5076$ and $1.4756$, $q_4=1.890$ and $1.897$) are used
only to estimate the digitization spread and are not averaged into the
anchor. Sixty replicas give $\rho=1.5137\pm0.0108$,
$q_4=1.899\pm0.015$, and $\Tc^{\rm ME}=332.9\pm4.2$~K at $\mu^*=0.10$;
the replica $q_4$ differs from the central A2 value $1.8996$ by
$0.065\sigma$. The digitized spectrum itself gives
$\Tc^{\rm ME}=332.997$ and $300.854$~K at $\mu^*=0.10$ and $0.16$, to
within $1.3\%$ of the reported $329$ and $303$~K; the full and uncorrected
Allen--Dynes forms give $299.03$/$251.23$~K and $185.12$/$168.13$~K.
At the exact A2 moments, ten unconstrained runs give
$W=23.20\pm0.74\%$ and a union interval of $282.85$--$361.56$~K
($W\ge24.4\%$, midpoint $322.20$~K; $\Tc^{\rm AD}=299.03$~K, $+7.75\%$).
Five constrained pairs with the same-spectrum value $q_4=1.8996$ fixed
give $W=5.89\pm0.26\%$ and a union of $6.24\%$
($321.97$--$342.69$~K), a union ratio $0.255$. All $30$ endpoints pass
the moment, $q_4$, positivity, window and $\sigma_{\min}$ checks (moment
residuals $\le4.3\times10^{-14}$, $|q_4|$ residuals
$\le1.6\times10^{-13}$, minimal actual $\sigma=2.5$~meV, and $N=300$
versus $N=150$ $\Tc$ differences $\le0.02$~K). This third anchor is
illustrative: the anharmonic $250$~GPa entry of Ref.~\cite{He2024LaScH}
has no public spectrum and is not used as an anchor.

\begin{table}[htbp]
\centering
\caption{Input spectra, moments, symmetric-kernel solutions, and searched
envelope. The listed $\lambda$, $\Wlog$, $\rho$, $q_4$, $\mu^*$,
$\Tc^{\rm ME}$, $\Tc^{\rm AD}$, and $R_{0.2}$ values are evaluated at the
exact input moments; $\Tc^{\rm AD}$ uses the exact moments as well. $q_4$
is defined in the text and SM. The envelope width $W$ (in percent) is the
ten-run union: for $\mathrm{H_3S}$ and $\mathrm{CaH_6}$ at the rounded
nominal anchor nodes ($\Wlog=110.0$ and $87.4$~meV, $\rho=1.14$ and $1.27$),
and for $\mathrm{LaSc_2H_{24}}$ at the exact A2 input moments. $W_{q_4}$ is
the union width with the same-spectrum fourth moment fixed: for
$\mathrm{H_3S}$ and $\mathrm{CaH_6}$ it uses five independent seeds from
the fixed-$q_4$ control batch of Table~\ref{tab:constraints} (same-batch
unconstrained union widths $7.21\%$ and $13.63\%$), whereas for
$\mathrm{LaSc_2H_{24}}$ it uses five constrained pairs. Each $W$ is the
union within its own search design. The
$\mathrm{LaSc_2H_{24}}$ $R_{0.2}$ entry is not used or evaluated here;
matching-statistics ensembles and $R_{0.2}$ variance decompositions are
reported only for $\mathrm{H_3S}$ and $\mathrm{CaH_6}$. Calculations use
$\omega_c=1000$~meV, $N=150$, and a $6000$-point phonon grid.}
\label{tab:mat}
\small
\begin{tabular}{@{}lcccccccccc@{}}
\toprule
material & $\mu^*$ & $\lambda$ & $\Wlog$ (meV) & $\rho$ & $q_4$ &
$\Tc^{\rm ME}$ (K) & $\Tc^{\rm AD}$ (K) & $R_{0.2}$ & $W$ & $W_{q_4}$ \\
\midrule
$\mathrm{H_3S}$ & 0.13 & 2.3453 & 109.98 & 1.1445 & 1.3705 & 251.99 & 229.71 & 4.861 & 7.2 & 1.90 \\
$\mathrm{CaH_6}$ & 0.10 & 3.2896 & 87.43 & 1.2674 & 1.6984 & 295.60 & 272.19 & 5.230 & 14.0 & 3.68 \\
$\mathrm{LaSc_2H_{24}}$ & 0.10 & 3.3400 & 84.79 & 1.5139 & 1.8996 & 332.997 & 299.03 & -- & 24.4 & 6.24 \\
\bottomrule
\end{tabular}
\end{table}

The physical comparison extends beyond the envelope. Setting $\mu^*=0$
reduces $W$ on average by about one fifth, with substantial node-to-node
scatter (SM); at the anchors the envelopes rise to $[320.0,338.2]$~K
($\mathrm{H_3S}$) and $[334.7,370.1]$~K ($\mathrm{CaH_6}$). At the main
endpoints the upper edge, single-Einstein value, and shared tighter bound
are $289.95$, $308.54$, and $418.98$~K ($69.2\%$) for $\mathrm{H_3S}$ at
$\rho=1.30$, and $378.17$, $393.17$, and $418.98$~K ($90.3\%$) at
$\mu^*=0$; for $\mathrm{CaH_6}$ at $\rho=2.00$ they are $452.38$, $507.60$,
and $635.30$~K ($71.2\%$), and $553.00$, $599.68$, and $635.30$~K ($87.0\%$)
at $\mu^*=0$. A change of $\mu^*$ from $0.10$ to $0.15$ shifts the input
$\Tc$ by $-8.5\%$ ($\mathrm{H_3S}$) and $-7.5\%$ ($\mathrm{CaH_6}$),
compared with $\pm W/2=\pm3.6\%$ and $\pm7.0\%$ from spectral shape; the two
uncertainties are therefore of the same order, with the $\mu^*$ uncertainty
slightly larger.

All rows of Table~\ref{tab:robust} use ten independent seeds and the same
search budget (two pooled five-seed batches for the nominal row). We quote
the $0.1/99.9\%$ window as nominal because it retains $99.8\%$ of the
coupling while staying clear of the support edges. The input-window boundary
is the largest single systematic for $\mathrm{H_3S}$: at $0.5/99.5\%$ and
$1/99\%$ its union falls by $13.6\%$ and $20.8\%$ relative to nominal,
whereas $\mathrm{CaH_6}$ changes by only $1.2\%$ and $2.9\%$, within the
run-to-run scatter. A logistic smooth cutoff (width $\delta_s=10$~meV) shifts both
edges by less than $1$~K and raises the unions by $0.25$ and $0.16$
percentage points, so the hard-cutoff widths are not limited by the cutoff;
raising $\omega_c$ to $2000$~meV with $\mu^*$ scaled logarithmically raises
the unions by $1.8\%$ and $2.0\%$ (SM).

\begin{table}[htbp]
\centering
\caption{Anchor envelope width $W$ (percent) under the stated variations.
Every row uses ten independent seeds with the same search budget; the first
entry is mean $\pm$ standard deviation over the runs, the second the union
of the same runs. The three $\sigma_{\min}$ rows are an independent
ten-seed series at the exact input moments, with $\sigma_{\min}=2.5$~meV as
a same-setting control. The nominal union spans $244.6$--$262.9$~K
($\mathrm{H_3S}$) and $269.1$--$309.7$~K ($\mathrm{CaH_6}$).}
\label{tab:robust}
\small
\begin{tabular}{@{}lcccc@{}}
\toprule
& \multicolumn{2}{c}{$\mathrm{H_3S}$} & \multicolumn{2}{c}{$\mathrm{CaH_6}$} \\
\cmidrule(lr){2-3}\cmidrule(lr){4-5}
variation & mean$\pm$sd & union & mean$\pm$sd & union \\
\midrule
nominal $0.1/99.9\%$, $\omega_c=1000$ ($N=10$) & $6.91\pm0.24$ & 7.22 & $13.16\pm0.47$ & 14.01 \\
$\sigma_{\min}=2.5$~meV (independent batch) & $6.96\pm0.21$ & 7.44 & $13.29\pm0.49$ & 14.22 \\
$\sigma_{\min}=1.25$~meV & $7.49\pm0.17$ & 7.80 & $13.81\pm0.37$ & 14.56 \\
$\sigma_{\min}=5.0$~meV & $5.88\pm0.18$ & 6.20 & $11.93\pm0.43$ & 12.74 \\
smooth cutoff ($\delta_s=10$~meV) & $7.14\pm0.18$ & 7.47 & $13.43\pm0.53$ & 14.17 \\
window $0.5/99.5\%$ & $5.97\pm0.19$ & 6.24 & $13.14\pm0.54$ & 13.84 \\
window $1/99\%$ & $5.45\pm0.12$ & 5.72 & $12.89\pm0.45$ & 13.61 \\
$\omega_c=2000$~meV (log $\mu^*$) & $7.01\pm0.20$ & 7.35 & $13.80\pm0.33$ & 14.29 \\
window lower edge $20$~meV & $6.27\pm0.17$ & 6.53 & -- & -- \\
window lower edge $30$~meV & $5.17\pm0.20$ & 5.56 & -- & -- \\
\bottomrule
\end{tabular}
\end{table}

\FloatBarrier
\section{Conclusion}
\label{sec:conclusion}

The three moments $(\lambda,\Wlog,\Wbar)$ do not determine $\Tc$. For the
$\mathrm{CaH_6}$-shaped illustrative spectrum, the searched input-window
envelope gives $W\ge14.0\%$ (union of ten runs; $13.2\pm0.5\%$ per run;
$\sigma_{\min}=2.5$~meV, rising to $14.6\%$ at $\sigma_{\min}=1.25$~meV) and
$13.6$--$14.0\%$ across three windows; $\mathrm{H_3S}$ is narrower
($W\ge7.2\%$; $7.8\%$ at $\sigma_{\min}=1.25$~meV), and the digitized
$\mathrm{LaSc_2H_{24}}$ spectrum ($\rho=1.514$) gives $W\ge24.4\%$. These
three illustrative inputs show non-zero search widths in different
parameter regimes and suggest increasing shape sensitivity with $\rho$;
they do not by themselves establish a universal $W(\rho)$ law. All values
are search-observed lower bounds. For each illustrative case, the searched
interval implies that no single estimate based only on the three moments
can represent all admissible spectra to better than half of the observed
interval width, i.e.\ $\pm7.0\%$ for $\mathrm{CaH_6}$, $\pm3.6\%$ for
$\mathrm{H_3S}$, and $\pm12.2\%$ for $\mathrm{LaSc_2H_{24}}$. This width
measures the theoretical freedom of spectra sharing the same moments within
the stated search class; it is not
an error bar on the experimental $\Tc$ of a real material, nor a claim that
the extremal spectra are realized. Because the cleaned $\mathrm{H_3S}$
input cannot be independently reproduced from its raw QE output, it serves
as an illustrative example; the quantitative weight rests on the
$\mathrm{CaH_6}$-shaped and $\mathrm{LaSc_2H_{24}}$ anchors.

The shape uncertainty is therefore of the same order as the $\mu^*$
uncertainty for the $\mathrm{H_3S}$- and $\mathrm{CaH_6}$-shaped inputs.
One more moment buys substantial information: fixing $q_4$ reduces the
searched envelope width to approximately one quarter of its unconstrained
value in all three illustrative cases and narrows the $\Tc$ interval to
$\pm0.9\%$ ($\mathrm{H_3S}$), $\pm1.8\%$ ($\mathrm{CaH_6}$), and
$\pm3.1\%$ ($\mathrm{LaSc_2H_{24}}$);
fixing all four band shares still leaves $51$--$66\%$ for the
$\mathrm{H_3S}$- and $\mathrm{CaH_6}$-shaped inputs. For those two
materials the gap ratio $R_{0.2}$ is much less elastic than $\Tc$: it
inherits only $11$--$19\%$ of the relative $\Tc$ variation, and
$53$--$59\%$ of its within-box variance in $\mathrm{CaH_6}$ is
shape-specific. No corresponding $R_{0.2}$ ensemble claim is made for
$\mathrm{LaSc_2H_{24}}$.

\begin{acknowledgments}
This work was supported by the Science Research Foundation for High-Level Talents of Anhui University of Science and Technology under Grant YJ20240002 and by the National Natural Science Foundation of China under Grant No. 11304318.
\end{acknowledgments}

\setlength{\bibsep}{0pt plus 0.5ex}
\bibliography{ref}

\end{document}